\documentclass[draft]{agujournal2019}
\usepackage{url} %
\usepackage{lineno}
\usepackage[inline]{trackchanges} %
\usepackage{soul}
\renewcommand{\hl}[1]{#1}

\makeatletter
\let\agu@makecaption\@makecaption
\renewcommand{\@makecaption}[2]{\begingroup
  \renewcommand{\small}{\fontsize{8}{10}\selectfont}%
  \agu@makecaption{#1}{#2}\endgroup}
\makeatother

\draftfalse

\journalname{Geophysical Research Letters}

\begin{document}
\justifying

\title{
Eddy-Structured Overturning and Diapycnal Flux over Abyssal Slopes
}

\authors{Huaiyu Wei\affil{1}, Andrew L. Stewart\affil{1,2}, James C. McWilliams\affil{1}, Pierre Damien\affil{1}, Jeroen Molemaker\affil{1}}

\affiliation{1}{Department of Atmospheric and Oceanic Sciences, University of California, Los Angeles, Los Angeles, California, USA}
\affiliation{2}{Centre for Ocean and Atmospheric Sciences, University of East Anglia, Norwich, UK}

\correspondingauthor{Huaiyu Wei}{hywei@atmos.ucla.edu}

\begin{keypoints}
\item Closure of the global abyssal circulation via seafloor upwelling is superficially opposed by Ekman downwelling due to prograde flows.
\item Eddy-induced transport opposes the downhill Ekman flow and leads to a residual uphill flow, reconciling with the net diapycnal upwelling.
\item Vertical eddy buoyancy fluxes oppose common parameterizations as they result from potential vorticity mixing over sloping seafloors.
\end{keypoints}

\begin{abstract}

The abyssal ocean is a vast carbon and heat reservoir whose dense waters must lighten and upwell to close the global overturning circulation. Theory places this upwelling within bottom boundary layers over slopes, where bottom-intensified mixing meets the insulating seafloor. However, eddy-driven prograde flows prevail over abyssal slopes, and their downhill Ekman transport remains to be reconciled with this upwelling.
Using idealized simulations
and an eddy-resolving Pacific simulation, we find that eddies reshape abyssal stratification and diapycnal upwelling. Eddy-induced uphill transport opposes the downhill Ekman transport. The small residual transport balances mixing, which drives upwelling in a thin near-bottom layer, downwelling above it, and weak interior upwelling. The abyssal vertical eddy buoyancy flux is mostly downward, opposite to common parameterizations that release available potential energy, but consistent with potential vorticity mixing by eddies.
These findings highlight the role of eddies in the return pathway of the abyssal overturning circulation. 

\end{abstract}

\section*{Plain Language Summary}

Near Antarctica, the ocean's densest waters sink to fill its deepest layers, which store vast amounts of carbon and heat.
To sustain the global ocean circulation, these waters must become lighter through mixing and rise again. Theory predicts that this rising happens mainly within a thin turbulent layer next to the sloping seafloor. Yet, recent studies show that eddies (swirling currents tens to hundreds of kilometers wide) act together with Earth’s rotation to drive water downhill over sloping seafloors. To reconcile these seemingly contradictory findings, we simulate flow over an undersea ridge with and without eddies, and analyze a realistic Pacific Ocean simulation that resolves eddies. We find that eddies also carry water uphill, opposing the downhill mean flow. Right next to the seafloor, eddies carry slightly more water uphill than the mean flow carries downhill, leaving a weak net uphill flow where deep waters rise. Our results suggest that the classical picture of how deep waters return toward the surface must be redrawn to include eddies. Ocean models that are too coarse to simulate eddies may need new ways to represent their effects to avoid serious biases in deep ocean circulation and the transport of trace gases.

\section{Introduction}\label{sec:intro}
The abyssal ocean is a vast carbon and heat reservoir that modulates climate over centennial to millennial timescales \cite{JohnsonPurkey-2024-warming,Menviel-2027-SouthernOcean}.  The abyssal ocean circulation is fed by dense waters formed near Antarctica, which sink and spread across the global ocean basins \cite<e.g.,>{solodoch2022does,Silvano-2023-AABW}. These
dense waters must rise back across isopycnals to close the global overturning circulation, but their return pathways remain a long-standing question in oceanography.

\begin{figure}
\centering\includegraphics[width=1\linewidth]{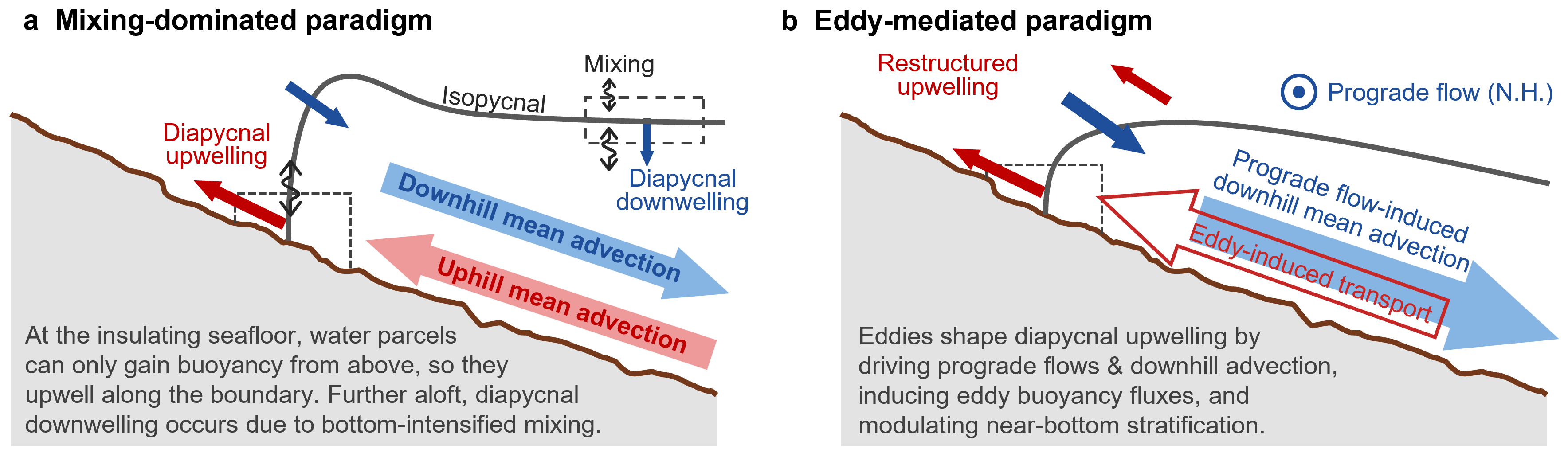}
\caption{Sketch of the Eulerian-mean flow (broad filled arrows) and buoyancy balance in two paradigms of near-bottom diapycnal upwelling over a sloping seafloor. Narrow arrows show the mixing tendency: diapycnal upwelling (buoyancy gain, dark red) and downwelling (buoyancy loss, dark blue). Dashed boxes are water parcels. Mean advection balances the mixing tendency in (a), and mean and eddy advection together balance it in (b). (a) The mixing-dominated paradigm, as in the 2D simulation (Figures~\ref{fig:ridge}b and \ref{fig:ridge}g).
(b) The eddy-mediated paradigm. Eddies drive a prograde flow, whose bottom Ekman transport (broad light blue arrow) carries water downhill, against an uphill eddy-induced transport (red-outlined arrow; Figures~\ref{fig:ridge}c and \ref{fig:ridge}d). Eddies also tilt the isopycnals toward slope-parallel (Figures~\ref{fig:ridge}f and \ref{fig:eddyflux}a). The mixing-driven diapycnal upwelling is restructured (compare Figures~\ref{fig:ridge}f and \ref{fig:ridge}g).}
\label{fig:paradigms}
\end{figure}

In ``Abyssal Recipes'', \citeA{Munk-1966-AbyssalRecipes} envisioned the return pathway as uniform diapycnal upwelling (i.e., the lightening of water by turbulent mixing) across the ocean interior. However, observed turbulent mixing is enhanced near rough and sloping topography \cite{Polzin-1997-Mixing, Ledwell-2000-mixing}, which led to a revised recipe \cite{Polzin-2009-AbyssalRecipe}: the downward turbulent buoyancy flux strengthens toward the seafloor, and water within this bottom-intensified mixing layer loses buoyancy and downwells. Because no buoyancy crosses the seafloor (assuming negligible geothermal heat flux), the buoyancy flux must converge within a thin bottom boundary layer (BBL), where water gains buoyancy and upwells \cite{phillips_flows_1970, wunsch_oceanic_1970,Garrett-1990-BoundaryMixing}. Abyssal waters are therefore argued to rise mainly within thin BBLs over sloping topography \cite<Figure~\ref{fig:paradigms}a;>{Ferrari-2016-OceanMixing, McDougallFerrari-2017-abyssal}. Substantial efforts have been dedicated to evaluating the three-dimensional circulation that emerges from this slope-adjacent upwelling \cite<e.g.,>{CalliesFerrari-2018-mixing,Drake-2020-abyssal,Drake-2022-abyssal,PtersonCallies-2022-rapid,PetersonCallies-2023-coupling,PetersonCallies-2026-basin}, investigating the role of BBL submesoscale eddies \cite<e.g.,>{Callies-2018-restratification,Wenegrat-2018-submesoscale,RuanCallies-2020-MixingCanyons}, assessing the impacts of topographic shape \cite{Lavergne-2017-seafloor,Holmes-2018-topography}, seamounts \cite{Mashayek-2024-SeamountsUpwelling}, and tides \cite{Ruan-2025-tide,Garabato-2025-GRL,Ma-2026-TidalShear,Ruan-2026-tide}, and observing upwelling in fracture zone valleys \cite{Thurnherr-2020-fracture} and directly in a submarine canyon \cite{Wynne-2024-ObservationsUpwelling,Alford-2025-BLT}.

Recent studies highlight a component that is missing from the slope-adjacent upwelling paradigm: the abyssal ocean is dominated by prograde flow \cite{Schubert-2025-downhill, McWilliams-2026-semi}, which is also known as topostrophy or the ``Neptune effect'' \cite{Holloway-2008-observing}. Prograde flow is directed along isobaths in the direction of topographic wave propagation, i.e., with shallower water to its right (left) in the Northern (Southern) Hemisphere. The prograde flow drives a {\it downhill} bottom Ekman transport (Figure~\ref{fig:paradigms}b), opposite to the {\it uphill} mixing-driven flow near the seafloor (Figure~\ref{fig:paradigms}a). In a steady state, this downhill advection of lighter water would require turbulent mixing that densifies the water (i.e., diapycnal downwelling) throughout the BBL, which makes the diapycnal return pathway of abyssal waters even more puzzling.

A key to solving this puzzle lies in mesoscale eddies, which have long been recognized to transport buoyancy, modulate stratification, and induce an overturning that opposes the Eulerian-mean overturning, leaving a much weaker residual overturning \cite<e.g.,>{GM-1990-isopycnal, Danabasoglu-1994-GM, MarshallRadko03}. The prograde flow itself has also long been explained by theories of eddy-topography interaction \cite{BrethertonHaidvogel-1976-Neptune, Holloway-1987-Neptune}, and eddy-resolving simulations attribute it to mesoscale eddies that mix the potential vorticity (PV) gradient imposed by the sloping seafloor \cite{Adcock&Marshall-2000-PV, Stewart-2024-Rectification, Wei-2026-prograde}. 
Near the seafloor, eddy buoyancy fluxes have mostly been examined for submesoscale eddies generated within the bottom mixing layer, which restratify it \cite{Callies-2018-restratification, Wenegrat-2018-submesoscale, RuanCallies-2020-MixingCanyons, Drake-2022-abyssal}. 
Realistic simulations have examined how the prograde flow and eddies modulate diapycnal upwelling \cite<e.g.,>{Capo-2024-abyssal}, but their complex bathymetry makes it difficult to isolate the role of eddies.
As a result, how the downhill flow and mesoscale eddies affect near-bottom diapycnal upwelling over sloping topography remains poorly understood.

This study addresses the role of mesoscale eddies in the abyssal upwelling paradigm, metaphorically stirring a new ingredient into the abyssal recipe. 
Our diagnostics reveal an eddy-mediated paradigm of near-bottom upwelling (Figure~\ref{fig:paradigms}b), in which eddy buoyancy fluxes induce an uphill transport that opposes the downhill Ekman transport of the eddy-driven prograde flow. Eddies also tilt isopycnals toward slope-parallel and sustain near-bottom stratification, which reshapes the structure of diapycnal upwelling.

\section{Idealized and realistic simulations}\label{sec:simulations}
We first conduct three-dimensional (3D) eddying and two-dimensional (2D) non-eddying simulations of an idealized mid-ocean ridge. Both have parameters representative of the abyssal ocean and the same time-mean abyssal diffusivity, so comparing them helps identify the effects of eddies. We then conduct a realistic Pacific simulation to assess these effects across a wide range of parameter regimes. All three simulations use the UCLA version of the Regional Oceanic Modeling System \cite<ROMS;>{ShchepetkinMcWilliams-2005-ROMS}.

The 3D eddying simulation follows the reference ridge configuration of \citeA{Wei-2026-prograde}. A 2,000-m-high ridge rises from a 5,000-m-deep basin in a doubly periodic domain on an $f$-plane, with $f = 8\times10^{-5}$~s$^{-1}$ (Figure~\ref{fig:ridge}a). The steepest slope (hereafter the mid-slope) lies 300~km from the ridge crest. The simulation uses a horizontal grid spacing of 4~km and 160 terrain-following levels.
Vertical mixing is parameterized by the K-Profile Parameterization \cite<KPP;>{large1994KPP} in the surface and bottom boundary layers, together with Richardson-number-based and convective mixing throughout the water column. The time-mean BBL from KPP is about 50--70~m thick and spans 12--16 model levels. A random, purely rotational wind stress (0.75~N~m$^{-2}$ at an 80-km length scale) generates the eddies \cite{Stewart-2024-Rectification}. The equation of state is linear in temperature, $\theta$, with buoyancy $b=\alpha_\theta g\theta$ and $\alpha_\theta = 2\times10^{-4}$~$^\circ$C$^{-1}$. Unlike \citeA{Wei-2026-prograde}, we double the number of vertical levels, and we nudge temperature toward its initial profile and damp velocity within a 200-km-wide sponge band over the flat basin, centered on the periodic cross-ridge boundary.

The 2D simulation is configured with only two effective grid points in the along-ridge direction \cite{Dauhajre-2024-Frontogenesis,Xie-2023-bathymetry}, which precludes mesoscale eddies and hence both the eddy fluxes and the eddy-driven mean flow. The 2D simulation has no wind forcing and uses a prescribed vertical diffusivity \cite{Callies-2018-restratification,Drake-2022-abyssal,Ruan-2026-tide}, taken from the time- and along-ridge-mean diffusivity of the 3D simulation over model years 16--20 and reset to background values above 1,000~m depth to remove surface-enhanced mixing. 
The 3D simulation reaches a quasi-steady state by model year 15, as judged by its domain-integrated kinetic and available potential energy. We therefore analyze both ridge simulations over model years 16--20. The Supporting Information shows the prescribed diffusivity and the spin-up of the 3D simulation (\hl{Figures S1 and S2}).

The realistic simulation is a 6-km, tide-resolving ROMS simulation of the Pacific Ocean (Figure~\ref{fig:pacific}a) with the physical configuration of \citeA{Damien-2026-Pacific}. 
It is forced by hourly ERA5 atmospheric fields through bulk formulae, by daily fields from the GLORYS12V1 ocean reanalysis at its open boundaries, and by ten TPXO9 tidal constituents at the boundaries plus the astronomical tidal potential. The run restarts on 31 December 2018 from the Pacific simulation of \citeA{McWilliams-2026-semi}, which had adjusted for several years from GLORYS12V1 initial conditions to a statistical quasi-equilibrium between mesoscale eddies and large-scale currents. It has 100 terrain-following levels, 6--11 of which lie within 100~m of the seafloor at depths of 2,000--6,000~m, with a bottom level 4--8~m thick. It uses the same KPP-based vertical mixing as the 3D ridge simulation. Because we focus on the abyssal ocean, our Pacific analyses cover the seafloor deeper than 2,000~m and use time means over 2019--2021.

\section{Eddy-mediated abyssal overturning 
}\label{sec:idealized}

\begin{figure}
\centering\includegraphics[width=1\linewidth]{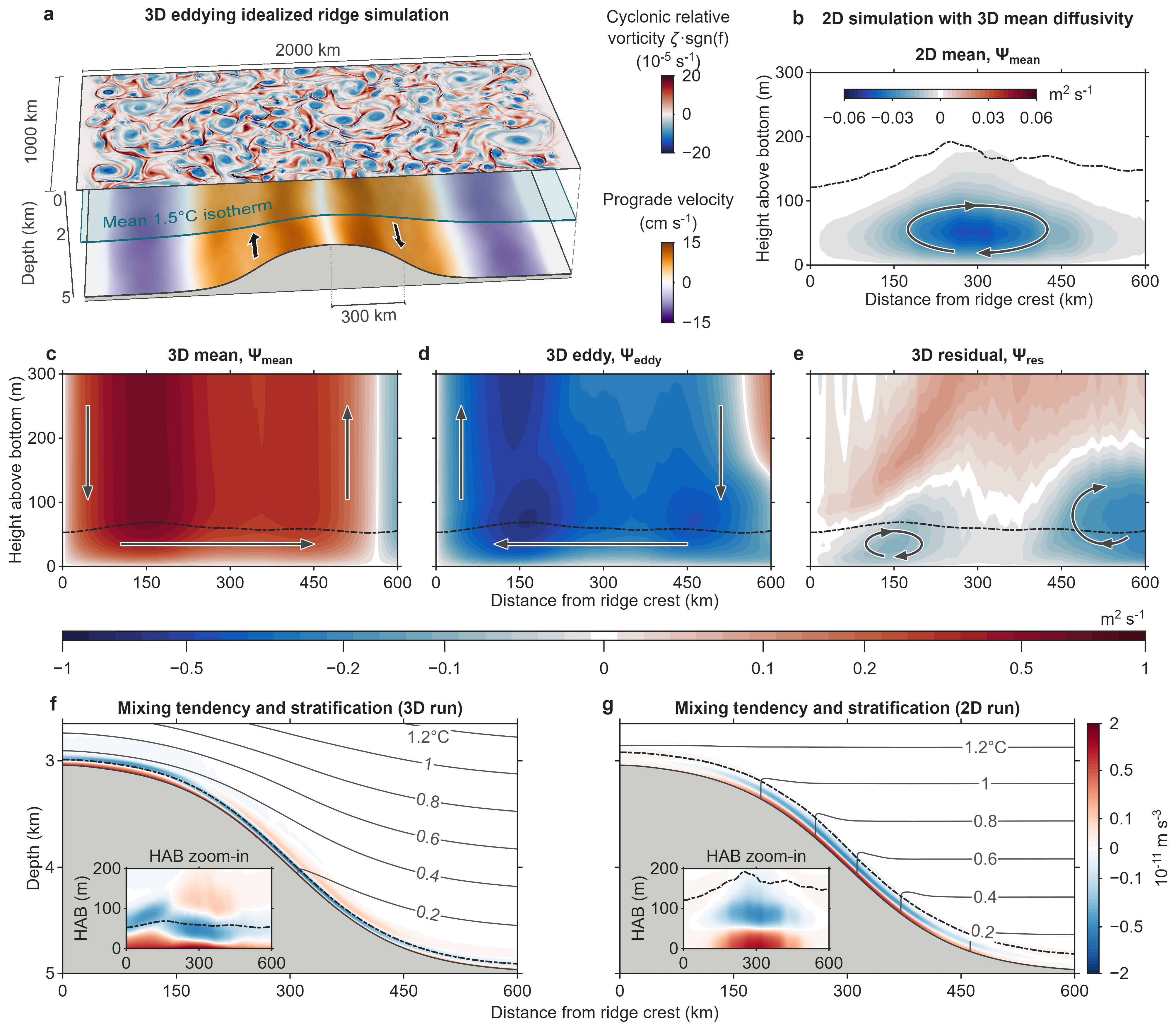}
\caption{Overturning and mixing over the idealized ridge, with and without eddies. (a) Snapshot of the cyclonic relative vorticity in the surface boundary layer (top) and the time-mean prograde velocity averaged over the bottom boundary layer (BBL) drawn on the seafloor in the 3D eddying simulation, with arrows showing the direction of the prograde flow.  (b, c) Eulerian-mean, (d) eddy-induced, and (e) residual  overturning streamfunctions. Arrows show the direction of the overturning.
 (f, g) Mixing tendency (positive for diapycnal upwelling) in the 3D and 2D simulations, with isotherms. The insets show the mixing tendency against height above bottom (HAB). In (c)--(f), dash-dot lines mark the time-mean top of the BBL diagnosed by KPP in the 3D simulation. KPP is off in the 2D simulation, so in (b) and (g) they mark where the time-mean temperature first exceeds its near-bottom value by 0.001$^\circ$C, a threshold that broadly reproduces the KPP BBL thickness when applied to the 3D simulation. 
 }
\label{fig:ridge}
\end{figure}

The idealized 3D simulation develops a vigorous mesoscale eddy field (Figure~\ref{fig:ridge}a).
The time-mean bottom flow over both flanks of the ridge is prograde, i.e., it has a positive prograde velocity,
\begin{equation}
u_\mathrm{p} = \mathbf{u} \cdot \tilde{\mathbf{s}} = \mathbf{u} \cdot \left( \frac{f\nabla h}{|f\nabla h|} \times \hat{\mathbf{z}} \right),
\label{eq:up}
\end{equation}
where $\mathbf{u} = (u, v, w)$ is the velocity vector, $\tilde{\mathbf{s}}$ is the along-isobath unit vector in the direction of topographic wave propagation, $h>0$ is the ocean depth, and $\hat{\mathbf{z}}$ is the vertical unit vector. 
This prograde flow has been attributed to eddy PV mixing over sloping topography \cite<see Figure 4 of>[and the tilted isotherm in Figure~\ref{fig:ridge}a]{Wei-2026-prograde}. Retrograde flows (i.e.,~$u_\mathrm{p}<0$) develop over the nearly flat part of the domain, because eddies transport prograde momentum from the flat region to the slope region \cite{Wei-2026-prograde}. Our analysis focuses on the slope region, i.e., within 600~km of the ridge crest.

To compare the cross-ridge overturning with and without eddies, we use streamfunctions per unit along-ridge width (Figures~\ref{fig:ridge}b--\ref{fig:ridge}e). They are averaged along the ridge and over its two flanks, and shown against distance from the ridge crest and height above bottom (HAB), $\tilde{z} = z + h$. The Eulerian-mean streamfunction integrates the time-mean downhill velocity from the seafloor up to a given HAB,
\begin{equation}
\Psi_\mathrm{mean}(x,\tilde{z}) = \int_{0}^{\tilde{z}} \overline{u_\mathrm{d}}(x,\tilde{z}^\dagger)\,\mathrm{d}\tilde{z}^\dagger,
\label{eq:psimean}
\end{equation}
where $x$ is the cross-ridge position, $\tilde{z}^\dagger$ is the variable of integration for $\tilde{z}$, $u_\mathrm{d}$ is the cross-ridge velocity, positive downhill on both flanks, and $\overline{\bullet}$ denotes the time and along-ridge mean. Positive values of $\Psi_\mathrm{mean}$ thus indicate net downhill transport below a given height. The residual streamfunction is the time-mean downhill transport of water colder than a given temperature $\theta^*$ \cite<e.g.,>{WolfeCessi-2014-MOC},
\begin{equation}
\Psi_\mathrm{res}(x,\theta^*) = \overline{\int_{0}^{h} u_\mathrm{d}(x,y,\tilde{z}^\dagger,t)\,\mathcal{H}\left[\theta^* - \theta(x,y,\tilde{z}^\dagger,t)\right]\mathrm{d}\tilde{z}^\dagger},
\label{eq:psires}
\end{equation}
where $y$ is the along-ridge position, $t$ is time, and $\mathcal{H}$ is the Heaviside step function. We compute $\Psi_\mathrm{res}$ in fine temperature classes and map it to HAB using the time-mean HAB of each isopycnal. The eddy-induced streamfunction is then $\Psi_\mathrm{eddy}(x,\tilde{z}) = \Psi_\mathrm{res}(x,\tilde{z}) - \Psi_\mathrm{mean}(x,\tilde{z})$. \hl{Text S1} details the computation of $\Psi_\mathrm{res}$.

The 2D simulation, which has no eddies, shows the classical mixing-driven overturning over a slope \cite{Garrett-1990-BoundaryMixing, CalliesFerrari-2018-mixing}. Water flows uphill near the seafloor and returns downhill above it, forming a single cell within the BBL, centered about 50~m above the seafloor (Figure~\ref{fig:ridge}b). 
Without eddies, this Eulerian-mean overturning also represents the residual overturning.

In the 3D simulation, the near-bottom Eulerian-mean overturning has the opposite direction, carrying water downhill within the BBL (Figure~\ref{fig:ridge}c). Its peak transport (0.62~m$^2$~s$^{-1}$) far exceeds that of the 2D cell (0.044~m$^2$~s$^{-1}$). This downhill flow is consistent with the bottom Ekman transport of the prograde flow \cite{McWilliams-2026-semi, Wei-2026-prograde}. However, eddies induce an overturning that opposes the Eulerian-mean overturning with comparable strength (Figure~\ref{fig:ridge}d). The near-bottom residual overturning, which is associated with diapycnal mixing \cite<e.g.,>{MarshallRadko03}, is thus a small difference between two large transports.
Despite these different dynamics, the 3D residual overturning retains an uphill cell next to the seafloor, in the same sense as the 2D cell, because the eddy-induced overturning exceeds the mean overturning there (Figure~\ref{fig:ridge}e).
Higher up, the eddy-induced overturning is weaker, leaving a small downhill residual.
The uphill cell is a consequence of the insulating bottom boundary condition, which necessarily leads to upwelling very near the bottom (Figure~\ref{fig:paradigms}a).

The eddies also reshape the abyssal stratification. In the 2D simulation, the isotherms remain flat in the interior. Near the bottom, mixing and the insulating boundary condition 
bend them down to meet the slope within the temperature-defined BBL (150--200~m HAB; Figure~\ref{fig:ridge}g), about three times the time-mean BBL thickness of the 3D simulation. In the 3D simulation, the isotherms instead tilt toward slope-parallel over the whole flank (Figure~\ref{fig:ridge}f), consistent with eddy PV mixing \cite<e.g., Figure 3 of>{Wei-2026-prograde}. The isotherms that reach the seafloor also bend down to meet it, but only within the much thinner BBL. The eddies thereby sustain a nontrivial near-bottom stratification that mixing erodes in the 2D simulation. \hl{Figures S3 and S4} show the BBL definitions and buoyancy gradients in the 3D and 2D simulations.

\section{Residual-mean diapycnal upwelling}\label{sec:pacific}

We use the time-mean buoyancy budget, following \citeA{Capo-2024-abyssal}, to quantify diapycnal upwelling and what balances it in the ridge and Pacific simulations:
\begin{equation}
\frac{\partial \overline{b}}{\partial t }  = \underbrace{-~\overline{\textbf{u}}  \cdot \nabla \overline{b}}_\mathrm{Mean~advection} \overbrace{-~\nabla\cdot \overline{\textbf{u}^\prime b^\prime}}^\mathrm{Eddy~advection} \underbrace{+~\tilde{\omega} |\nabla \overline{b}|}_\mathrm{Diapycnal~mixing},
\label{eq:budget}
\end{equation}
where $\overline{\bullet}$ is the time and along-ridge mean in the ridge simulations and the time mean in the Pacific simulation, $\bullet^\prime = \bullet - \overline{\bullet}$ is the deviation from this mean, and the last term is the mixing tendency (e.g., Figure~\ref{fig:ridge}f). Here $\tilde{\omega} = -\nabla\cdot\mathcal{B}/|\nabla\overline{b}|$ is the diapycnal velocity (positive for diapycnal upwelling), and $\mathcal{B}$ is the online-averaged small-scale turbulent buoyancy flux from the vertical mixing scheme and numerical mixing \cite{Schifano-2025-diapycnal}.
Eddy advection is computed as the total advection from online-averaged fluxes minus the mean advection from the time-mean fields. In the Pacific simulation, $\bullet^\prime$ also includes tides and other high-frequency motions, and we convert the temperature and salinity terms to buoyancy with the thermal expansion and haline contraction coefficients at the local time-mean state. 

Although both ridge simulations share the same time-mean abyssal diffusivity, their different stratification leads to distinct mixing tendencies. In the 2D simulation, the mixing tendency has two layers within the BBL: upwelling in roughly the bottom 50~m and downwelling above it (Figure~\ref{fig:ridge}g, inset). In the 3D simulation, it has three layers: upwelling in a thinner layer next to the seafloor, downwelling across the top of the BBL, and weak upwelling in the interior above (Figure~\ref{fig:ridge}f, inset). Within 150~km of the mid-slope, the mixing tendency in the bottom grid cell of the 3D simulation is about twice that of the 2D simulation. 
Integrated over each simulation's near-bottom upwelling layer, however, the 3D mixing tendency is only about half as large ($1.0\times10^{-10}$ versus $2.0\times10^{-10}$~m$^2$~s$^{-3}$). 
Besides the change in mean stratification, correlated eddy-induced fluctuations in diffusivity and stratification also contribute to the mixing tendency in the 3D simulation, as quantified in \hl{Figure S5}.

\begin{figure}
\centering\includegraphics[width=1\linewidth]{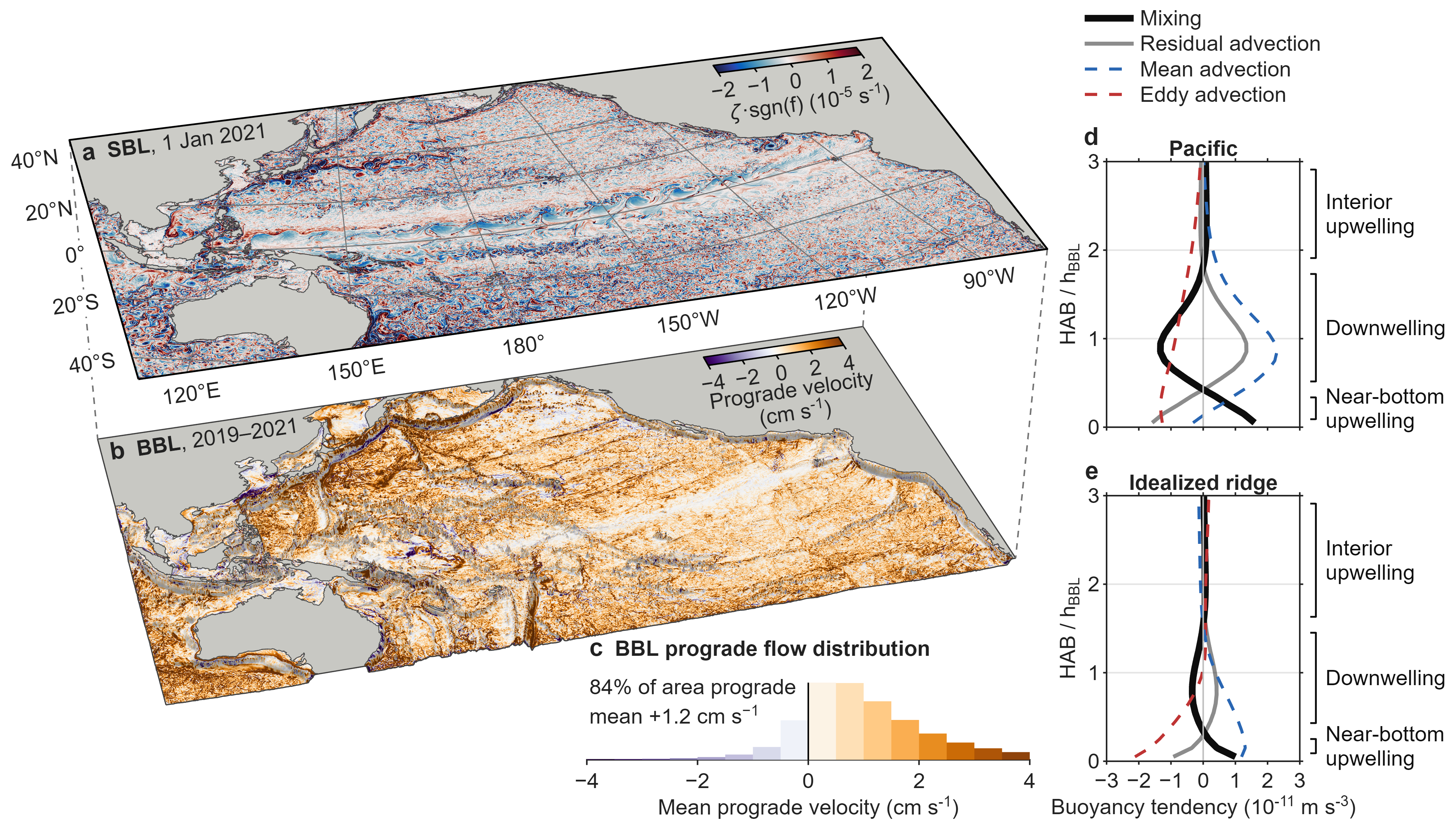}
\caption{Prograde bottom flow and the near-bottom buoyancy budget in a 6-km Pacific simulation, beside the idealized ridge.  (a) Instantaneous cyclonic relative vorticity in the surface boundary layer (SBL). (b) Time-mean prograde velocity, $u_\mathrm{p}$ (Equation~\ref{eq:up}), averaged over the BBL and drawn on the seafloor.  (c) Area-weighted distribution of the time-mean BBL prograde velocity over the seafloor deeper than 2,000~m. (d, e) Near-bottom buoyancy budgets in the Pacific simulation (2019--2021, averaged over the seafloor deeper than 2,000~m where the time-mean BBL flow is prograde) and in the idealized-ridge 3D eddying simulation (model years 16--20, within 150~km of the mid-slope on both flanks). Residual advection is the sum of mean and eddy advection. 
}
\label{fig:pacific}
\end{figure}

We next examine whether eddies reshape near-bottom diapycnal upwelling in a similar way in a realistic simulation. Like the idealized simulation, the Pacific simulation has a vigorous mesoscale eddy field (Figure~\ref{fig:pacific}a), and its time-mean flow within the BBL is predominantly prograde (Figure~\ref{fig:pacific}b). Over the seafloor deeper than 2,000~m, 84\% of the area is under prograde BBL flow, and the area-mean prograde velocity is $1.2$~cm~s$^{-1}$ (Figure~\ref{fig:pacific}c). This dominance agrees with earlier eddy-resolving simulations of the Pacific and other basins \cite{Schubert-2025-downhill,McWilliams-2026-semi}.

The near-bottom buoyancy budget in the Pacific, averaged where the BBL flow is prograde, shows a three-layer structure similar to that in the 3D ridge simulation (Figures~\ref{fig:pacific}d and \ref{fig:pacific}e): diapycnal upwelling in a thin layer next to the seafloor, diapycnal downwelling across the top of the BBL, and weak diapycnal upwelling in the interior above. Mean advection adds buoyancy over most of the BBL, whereas eddy advection removes buoyancy throughout it. The mean-advection buoyancy gain is consistent with the downhill bottom Ekman transport of the prograde flow, which carries lighter water from shallower depths (Section~\ref{sec:idealized}). The eddy-advection buoyancy loss is consistent with an opposing uphill eddy-induced transport carrying denser water from greater depths, as diagnosed over the ridge 
(Figure~\ref{fig:ridge}d).
The sum of the two advective terms, the residual advection, largely offsets the mixing tendency at each height. \citeA{Capo-2024-abyssal} found a similar layering and the same competition between mean and eddy advection in the western Mediterranean. Although the Pacific simulation differs from the idealized ridge in many respects (e.g., it includes tides and has more realistic forcing and topography), the two buoyancy budgets are qualitatively similar (Figures~\ref{fig:pacific}d and \ref{fig:pacific}e). \hl{Figure S6} shows each budget term over the ridge, and \hl{Figure S7} maps the near-bottom mean and eddy advection in the Pacific.

In summary, both idealized and realistic simulations indicate that eddies are key to reconciling near-bottom diapycnal upwelling with the downhill Ekman transport induced by the prograde flow.

\section{Plausible mechanism: eddy potential vorticity mixing}\label{sec:mechanism}

\begin{figure}
\centering\includegraphics[width=1\linewidth]{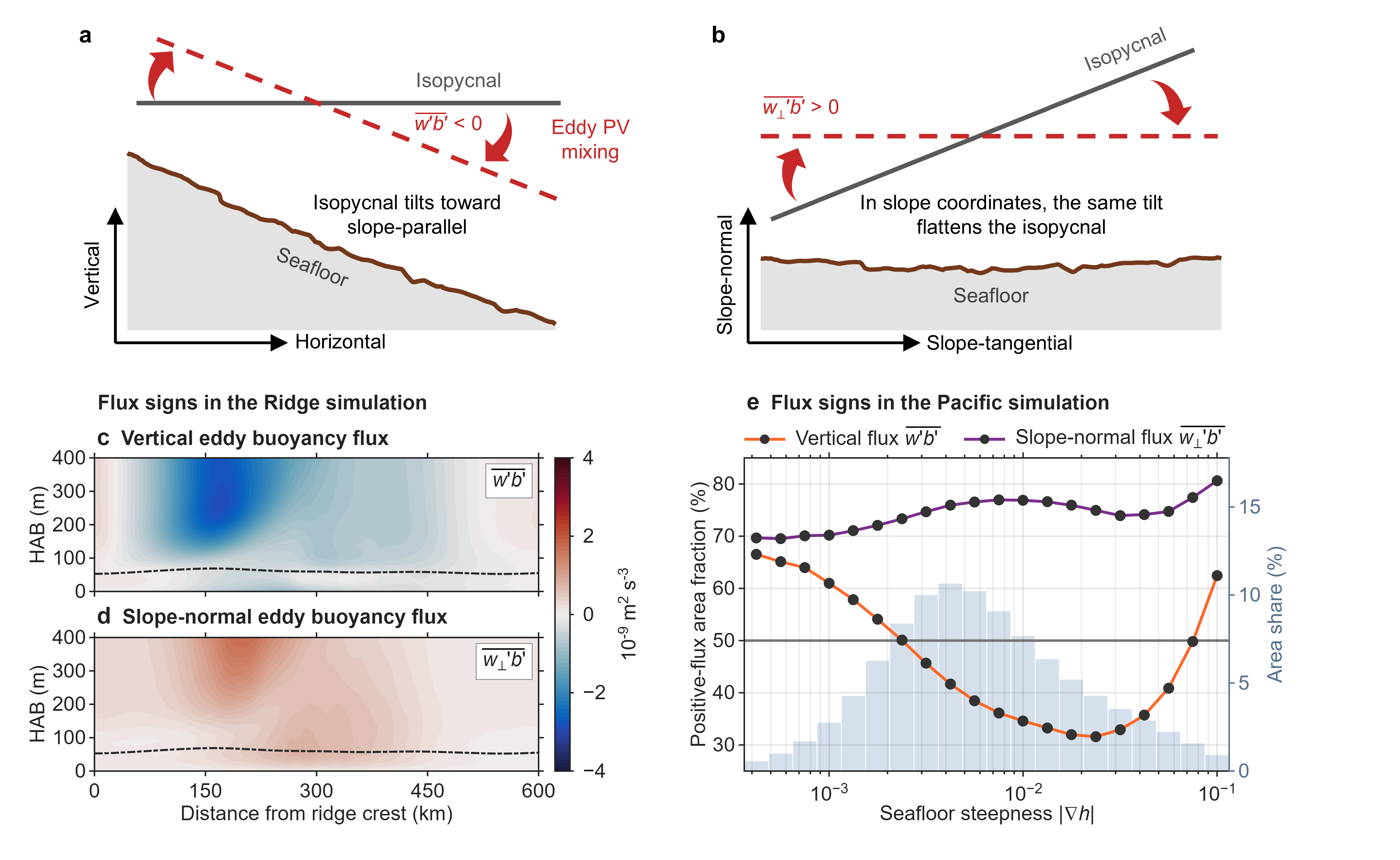}
\caption{Eddy buoyancy fluxes in the geopotential and slope-aligned frames. (a, b) Sketch of an isopycnal (gray) in the near-slope interior, tilted toward slope-parallel (red dashed) by eddy PV mixing, and the implied eddy buoyancy flux signs. (c, d) Eddy buoyancy fluxes in the 3D ridge simulation, averaged over model years 16--20, along the ridge, and over its two flanks. Dash-dot lines mark the time-mean top of the BBL. (e) Fraction of the Pacific seafloor deeper than 2,000~m in each steepness bin where the 2019--2021 mean flux integrated over the bottom 500~m is upward. Shaded bars show the area share of each steepness bin.
}
\label{fig:eddyflux}
\end{figure}

Previous studies have proposed that mesoscale eddies tend to homogenize abyssal PV over sloping topography, which tilts isopycnals toward slope-parallel and drives the abyssal prograde flow \cite<e.g.,>{Adcock&Marshall-2000-PV, Wei-2026-prograde}. Here we examine whether this mechanism also explains the eddy buoyancy fluxes (Figure~\ref{fig:eddyflux}) underlying the eddy advection in the near-bottom buoyancy budgets. This mechanism assumes weak non-conservative effects, and it applies to the abyssal ocean interior above the BBL.
In the geopotential frame, eddy mixing of PV lifts an initially horizontal isopycnal over the shallower seafloor and lowers it over the deeper seafloor (Figure~\ref{fig:eddyflux}a). This steepening increases the available potential energy and thus implies a downward vertical eddy buoyancy flux, $\overline{w'b'}<0$. In slope-aligned coordinates, however, the same isopycnal flattens (Figure~\ref{fig:eddyflux}b), which corresponds to an upward slope-normal eddy buoyancy flux, $\overline{{w_\perp}'b'}>0$. We compute this flux, positive away from the seafloor, as
\begin{equation}
\overline{{w_\perp}'b'} = \overline{w'b'}\cos\alpha + \overline{{u_\mathrm{d}}'b'}\sin\alpha,
\label{eq:wperp}
\end{equation}
where $\alpha = \arctan|\nabla h|$ is the slope angle of the seafloor and $u_\mathrm{d} = (u\,h_x + v\,h_y)/|\nabla h|$ is the horizontal velocity in the downhill direction, as in Equation~\ref{eq:psimean}. 

The ridge simulation supports this sign contrast: $\overline{w'b'}$ is mostly downward over the slope, although it turns upward where the seafloor flattens (Figure~\ref{fig:eddyflux}c), whereas $\overline{{w_\perp}'b'}$ is upward (Figure~\ref{fig:eddyflux}d). 
The downward $\overline{w'b'}$ contrasts with common eddy parameterizations, which aim to represent the release of available potential energy by baroclinic instability and thus yield a positive $\overline{w'b'}$. Eddy buoyancy fluxes that increase available potential energy over sloping seafloors have also been reported in quasi-geostrophic \cite{DengWang-2026-selective}, idealized primitive-equation \cite{WangStewart-2018-eddy,Wei-2026-prograde}, and realistic \cite{Capo-2024-abyssal} simulations.

The same sign contrast broadly holds over the Pacific, provided that the seafloor is neither too steep nor too flat (Figure~\ref{fig:eddyflux}e).
For example, over seafloor with $|\nabla h|\sim10^{-2}$, the slope-normal flux $\overline{{w_\perp}'b'}$ integrated over the bottom 500~m is upward over 77\% of the area, whereas the vertical flux $\overline{w'b'}$ is upward over only 35\%. The vertical flux is downward over more than half of the area in every bin from 2.7$\times10^{-3}$ to 6.5$\times10^{-2}$, which together cover 72\% of the analyzed seafloor. 
Near the surface, in contrast, $\overline{w'b'}$ is upward over most of the area, consistent with the view that eddies gain energy mainly from baroclinic instability in the upper ocean, while PV mixing by eddy stirring, which consumes eddy energy, may dominate over abyssal slopes \cite{Wei-2026-prograde,WangStewart-2018-eddy}. \hl{Figure S8} maps the vertical and slope-normal eddy buoyancy fluxes, and \hl{Figure S9} shows the sign distribution of $\overline{w'b'}$ in other depth ranges.

Because no flow crosses the seafloor, the slope-normal flux $\overline{{w_\perp}'b'}$ vanishes there, so an upward $\overline{{w_\perp}'b'}$ above the seafloor implies a divergence of the eddy buoyancy flux near the bottom, provided that the slope-tangential flux divergence is negligible (\hl{as shown in Figure S10}). This divergence is consistent with the buoyancy loss from eddy advection near the bottom (Figures~\ref{fig:pacific}d and \ref{fig:pacific}e).  Eddy PV mixing thus offers a plausible mechanism linking all three terms of the near-bottom buoyancy budget. It drives the prograde flow, whose bottom Ekman transport produces the mean advection, and implies the upward slope-normal eddy buoyancy flux, whose divergence produces the eddy advection. By tilting isopycnals toward slope-parallel, it also nontrivially shapes the near-bottom stratification and the mixing tendency.

\section{Conclusion}\label{sec:conclusion}

Abyssal waters are argued to rise mainly within thin BBLs over sloping topography \cite<e.g.,>{Ferrari-2016-OceanMixing}, yet the prograde flow that dominates the abyssal ocean drives a downhill bottom Ekman transport \cite<e.g.,>{McWilliams-2026-semi}, opposite to the uphill mixing-driven flow. This downhill flow has not been reconciled with near-bottom diapycnal upwelling, and the role of mesoscale eddies has remained unclear.
Comparing idealized simulations with and without eddies, together with a realistic Pacific simulation, we show that mesoscale eddies reshape near-bottom stratification and diapycnal upwelling over sloping topography.  Near the seafloor, the downhill Eulerian-mean overturning of the eddy-driven prograde flow is opposed by an eddy-induced overturning (Figures~\ref{fig:ridge}c--\ref{fig:ridge}e): mean advection carries lighter water downhill and eddy advection carries denser water uphill. It is their residual that largely balances the mixing tendency (Figures~\ref{fig:pacific}d and \ref{fig:pacific}e). Next to the seafloor, the eddy-induced overturning exceeds the mean overturning, so the residual overturning maintains an uphill cell there (Figure~\ref{fig:ridge}e). This uphill residual transport balances the near-bottom diapycnal upwelling, which persists despite the downhill Ekman transport but is confined to a thinner layer.  Eddies modulate the abyssal stratification (compare Figures~\ref{fig:ridge}f and \ref{fig:ridge}g), and diapycnal upwelling occurs both near the bottom and above the BBL in both the 3D ridge and Pacific simulations (Figures~\ref{fig:ridge}f, \ref{fig:pacific}d, and \ref{fig:pacific}e). Near slopes, the eddy buoyancy flux is mostly downward in the vertical but upward normal to the seafloor (Figure~\ref{fig:eddyflux}), consistent with eddy PV mixing tilting isopycnals toward slope-parallel, and with the eddy contribution to the buoyancy budget.

These results suggest that boundary-layer models without mesoscale eddies \cite<e.g.,>{Garrett-1990-BoundaryMixing, Ferrari-2016-OceanMixing} may not fully capture where abyssal waters cross isopycnals and rise over sloping seafloors. Our results also have implications for eddy parameterizations: the Gent--McWilliams closure, including its slope-aware variants, flattens isopycnals and releases available potential energy \cite{GM-1990-isopycnal, Wei-2024-GM, NummelinIsachsen-2024-slope, Sterl-2024-suppression}. Near abyssal slopes, however, the mesoscale eddies resolved here produce a mostly downward vertical eddy buoyancy flux, converting eddy kinetic energy to potential energy \cite<Figure~\ref{fig:eddyflux}c; see also>{Wei-2026-prograde}.  Near-bottom observations of eddy buoyancy fluxes over abyssal slopes, ideally in an eddy-energetic region, alongside direct measurements of diapycnal upwelling \cite<e.g.,>{Wynne-2024-ObservationsUpwelling}, could test these results.  Submesoscale eddies, which are expected to release available potential energy as they restratify the bottom mixing layer \cite{Callies-2018-restratification, Wenegrat-2018-submesoscale}, are not resolved in our simulations. The role of submesoscale eddies in the mesoscale eddy-structured abyssal upwelling should be addressed in future studies. 

Our simulations parameterize vertical mixing by KPP together with Richardson-number-based and convective mixing, which keeps the diffusivity elevated well above the BBL, up to about 200--300~m above the seafloor in the 3D ridge simulation. However, the simulated internal-wave fields are weak, especially in the idealized ridge, which has no tides, so the simulations likely underestimate the internal-wave-driven mixing observed over rough topography \cite{Polzin-1997-Mixing}. With the same time-mean diffusivity, the 2D simulation still reproduces the two layers of the mixing-dominated paradigm (Figure~\ref{fig:ridge}g), so the comparison isolates the effect of eddies. Our simulations also do not resolve canyons \cite{RuanCallies-2020-MixingCanyons, Ma-2026-TidalShear}.
In addition, the lack of closed ocean basins and dense-water formation \cite<e.g.,>{Ferrari-2016-OceanMixing, Drake-2020-abyssal, Lavergne-2016-consumption, Baker-2023-upwelling} prevents us from quantifying the exact return pathway of the abyssal circulation. Nonetheless, the agreement between the idealized ridge and the deep Pacific
suggests that mesoscale eddies shape where abyssal waters upwell over sloping topography. These findings highlight the role of eddy buoyancy fluxes in the return pathway of the abyssal overturning circulation and lay a foundation for representing them in coarse-resolution ocean models.

\section*{Open Research Section}
The UCLA-ROMS source code is available at \url{https://github.com/CESR-lab/ucla-roms}. The MATLAB scripts that generate the configuration and input files of the idealized ridge simulation are available at \url{https://github.com/HuaiyuWEI/ROMS_MOR}. The physical configuration of the Pacific simulation follows \citeA{Damien-2026-Pacific}, which is archived at \url{https://zenodo.org/records/15865625}. 
The model output shown in Figures~\ref{fig:ridge}--\ref{fig:eddyflux} and the scripts that plot the figures are available at \url{https://github.com/HuaiyuWEI/EddyAbyssalOverturning}. Their final version will be archived on Zenodo with a DOI upon acceptance.

\section*{Conflict of Interest disclosure}
The authors declare there are no conflicts of interest for this manuscript.

\acknowledgments
The authors thank Henri F. Drake, Xiaozhou Ruan, and Chunyu Ren for insightful discussions on the structure of the near-bottom stratification and the correlation between diffusivity and stratification. 
This work is supported by the Office of Naval Research (ONR Grant N00014-23-1-2812) and the National Aeronautics and Space Administration ROSES Physical Oceanography program (NASA Grant 80NSSC23K0357).
This work used the Expanse cluster operated by the San Diego Supercomputer Center \cite{ExpanseCluster} through allocation EES240122  from the Advanced Cyberinfrastructure Coordination Ecosystem: Services \& Support (ACCESS) program \cite{Boerner-2023-ACCESS}, which is supported by National Science Foundation grants \#2138259, \#2138286, \#2138307, \#2137603, and \#2138296.

\bibliography{GRL_references}

\end{document}

\title{Supporting Information for ``Eddy-Structured Overturning and Diapycnal Flux over Abyssal Slopes''}

\authors{Huaiyu Wei\affil{1}, Andrew L. Stewart\affil{1,2}, James C. McWilliams\affil{1}, Pierre Damien\affil{1}, Jeroen Molemaker\affil{1}}

\affiliation{1}{Department of Atmospheric and Oceanic Sciences, University of California, Los Angeles, Los Angeles, California, USA}
\affiliation{2}{Centre for Ocean and Atmospheric Sciences, University of East Anglia, Norwich, UK}

\begin{article}

\begin{figure}
\noindent\includegraphics[width=\textwidth]{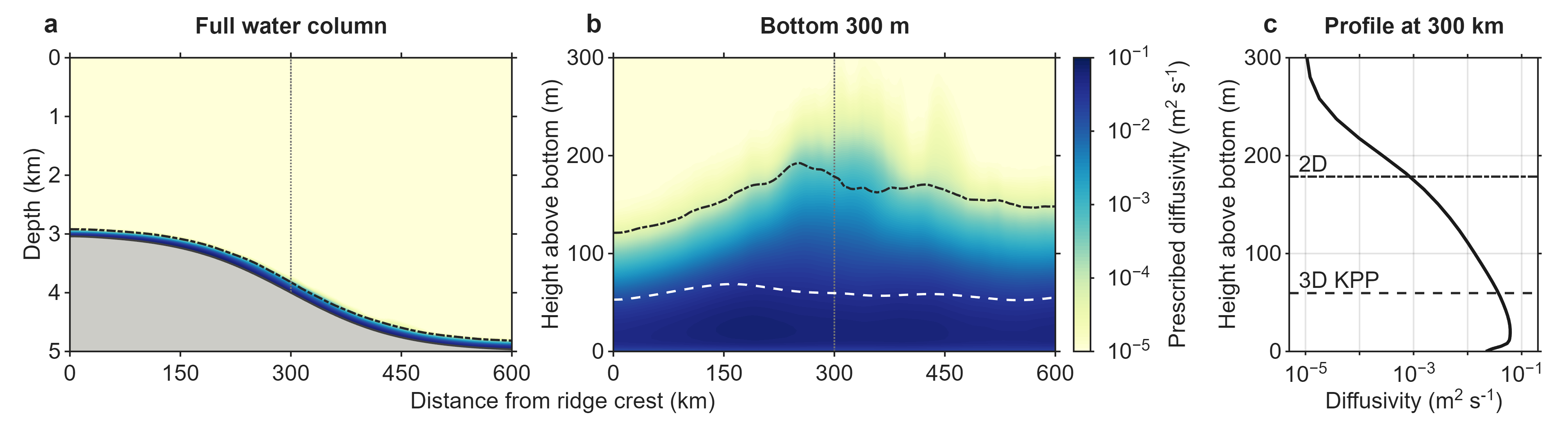}
\caption{Vertical diffusivity prescribed in the 2D simulation. (a) Over the full water column. (b) Over the bottom 300~m. (c) Profile at the mid-slope, 300~km from the crest, marked by the dotted lines in (a) and (b). The prescribed diffusivity is the time- and along-ridge-mean vertical diffusivity of the 3D simulation over model years 16--20, reset to the background value of $10^{-5}$~m$^2$~s$^{-1}$ above 1,000~m depth. It is constant in time and along the ridge and is shown averaged over the two ridge flanks. Dash-dot lines mark the top of the BBL in the 2D simulation, the height at which the time-mean temperature first exceeds its near-bottom value by 0.001$^\circ$C, as in Figures 2b and 2g. Dashed lines in (b) and (c) mark the time-mean top of the BBL diagnosed by KPP in the 3D simulation, for reference.}
\label{fig:diffusivity2D}
\end{figure}

\begin{figure}
\noindent\includegraphics[width=\textwidth]{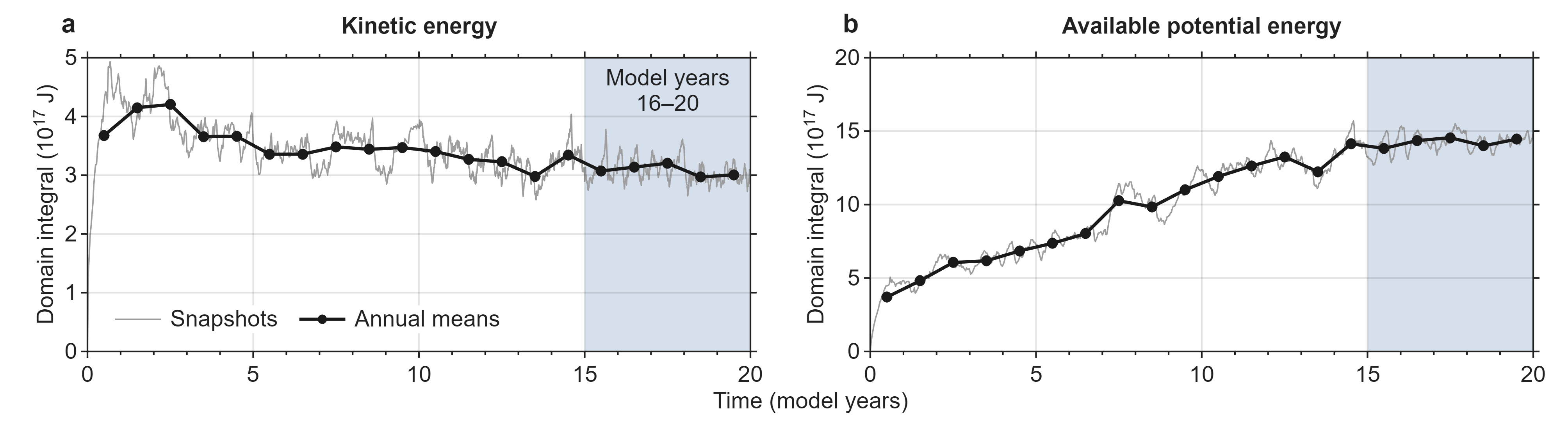}
\caption{Spin-up of the 3D ridge simulation. (a) Kinetic energy and (b) available potential energy, each integrated over the model domain. The available potential energy is the potential energy minus that of the same water rearranged adiabatically into its state of minimum potential energy. Gray lines show snapshots, every 10 days in model years 1--10 and daily afterward, and black dots show their annual means. Shading marks model years 16--20 (15 to 20 years after the start), over which both ridge simulations are analyzed. Over these years,  the magnitudes of the linear trends fitted
to the daily values are each less than 1\% of the corresponding mean per year.}
\label{fig:spinup}
\end{figure}

\begin{figure}
\noindent\includegraphics[width=\textwidth]{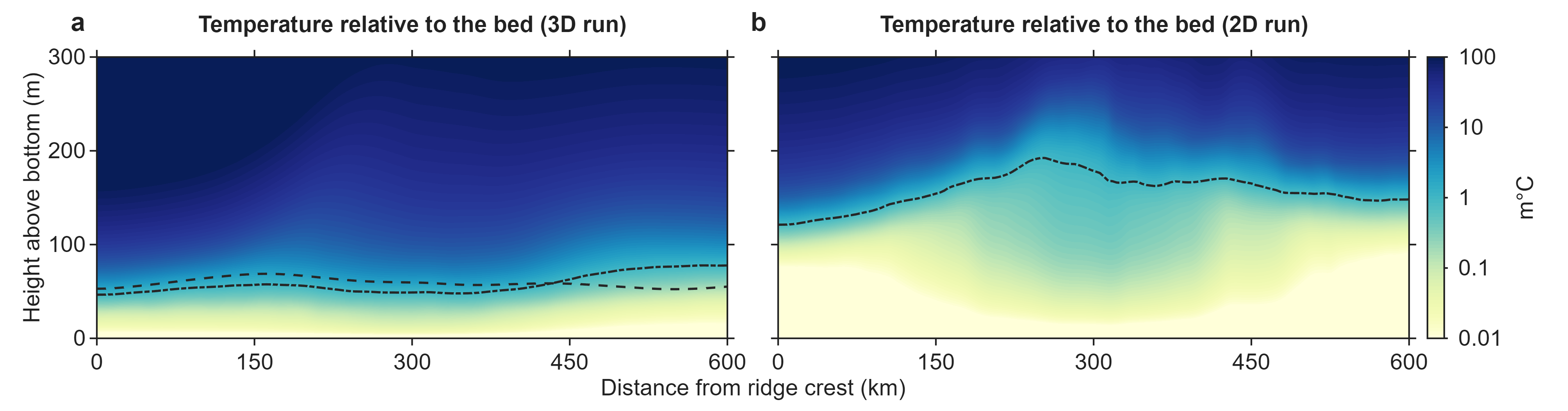}
\caption{Comparison of the KPP and temperature-threshold definitions of the BBL top in the ridge simulations. Colors show the time-mean temperature relative to its value at the lowest model level, $\overline{\theta}-\overline{\theta}_\mathrm{bed}$, in (a) the 3D and (b) the 2D simulation, averaged over model years 16--20, along the ridge, and over the two flanks. Dash-dot lines mark where $\overline{\theta}-\overline{\theta}_\mathrm{bed}$ first exceeds 0.001$^\circ$C, the BBL top used for the 2D simulation in Figures 2b and 2g. The dashed line in (a) marks the time-mean BBL top diagnosed by KPP, which the main text uses for the 3D simulation. 
}
\label{fig:bbldefinitions}
\end{figure}

\begin{figure}
\noindent\includegraphics[width=\textwidth]{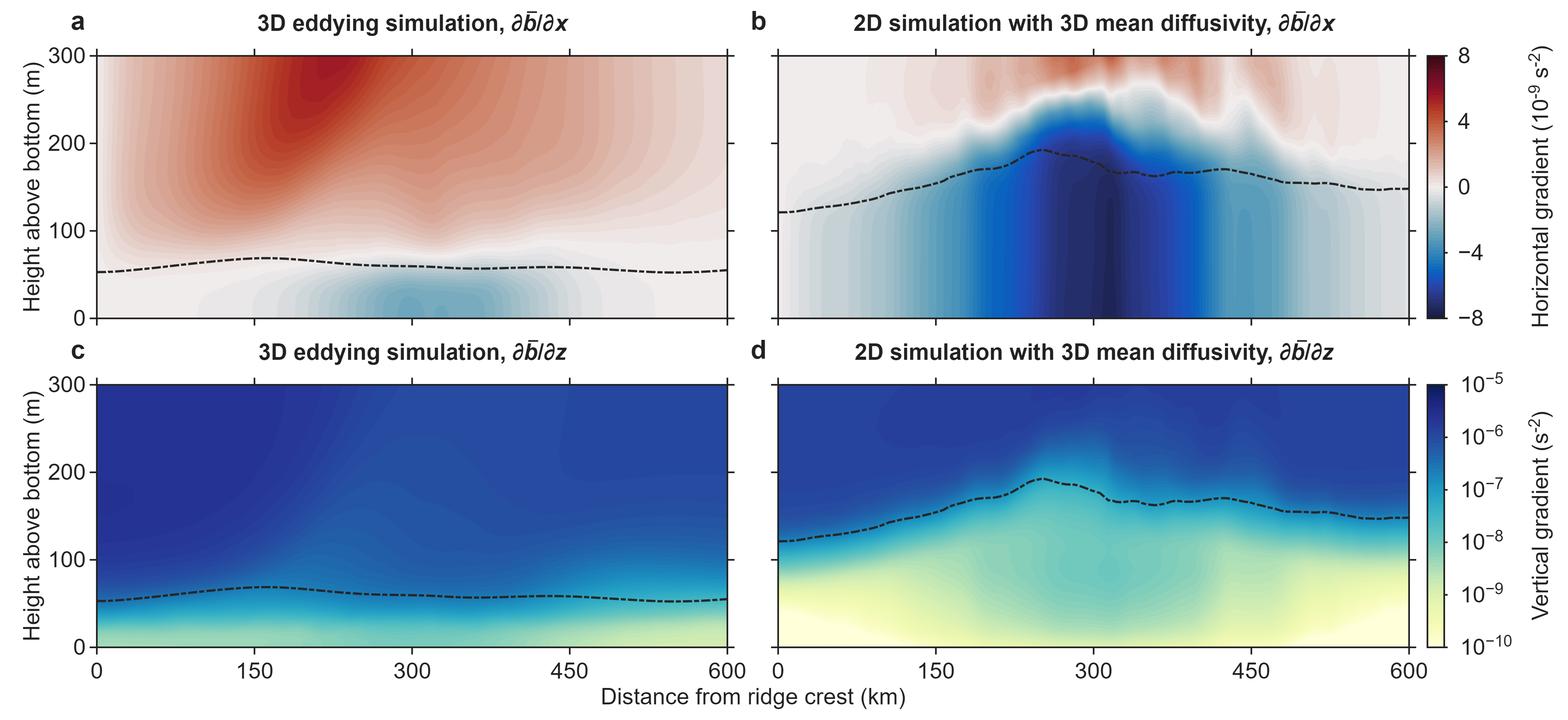}
\caption{Time-mean buoyancy gradients in the 3D and 2D simulations. (a, b) Horizontal buoyancy gradient, $\partial\overline{b}/\partial x$, where $x$ is the distance from the ridge crest, so that positive values mark buoyancy increasing away from the crest at fixed depth. (c, d) Vertical buoyancy gradient, $\partial\overline{b}/\partial z$, on a logarithmic color scale. Panels (a) and (c) show the 3D simulation and panels (b) and (d) the 2D simulation. The gradients are computed from the buoyancy averaged over model years 16--20 and along the ridge, and are then averaged over the two flanks. Dash-dot lines mark the time-mean top of the BBL, diagnosed by KPP in the 3D simulation and by the temperature criterion of Figure~\ref{fig:bbldefinitions} in the 2D simulation.}
\label{fig:gradients}
\end{figure}

\begin{figure}
\noindent\includegraphics[width=\textwidth]{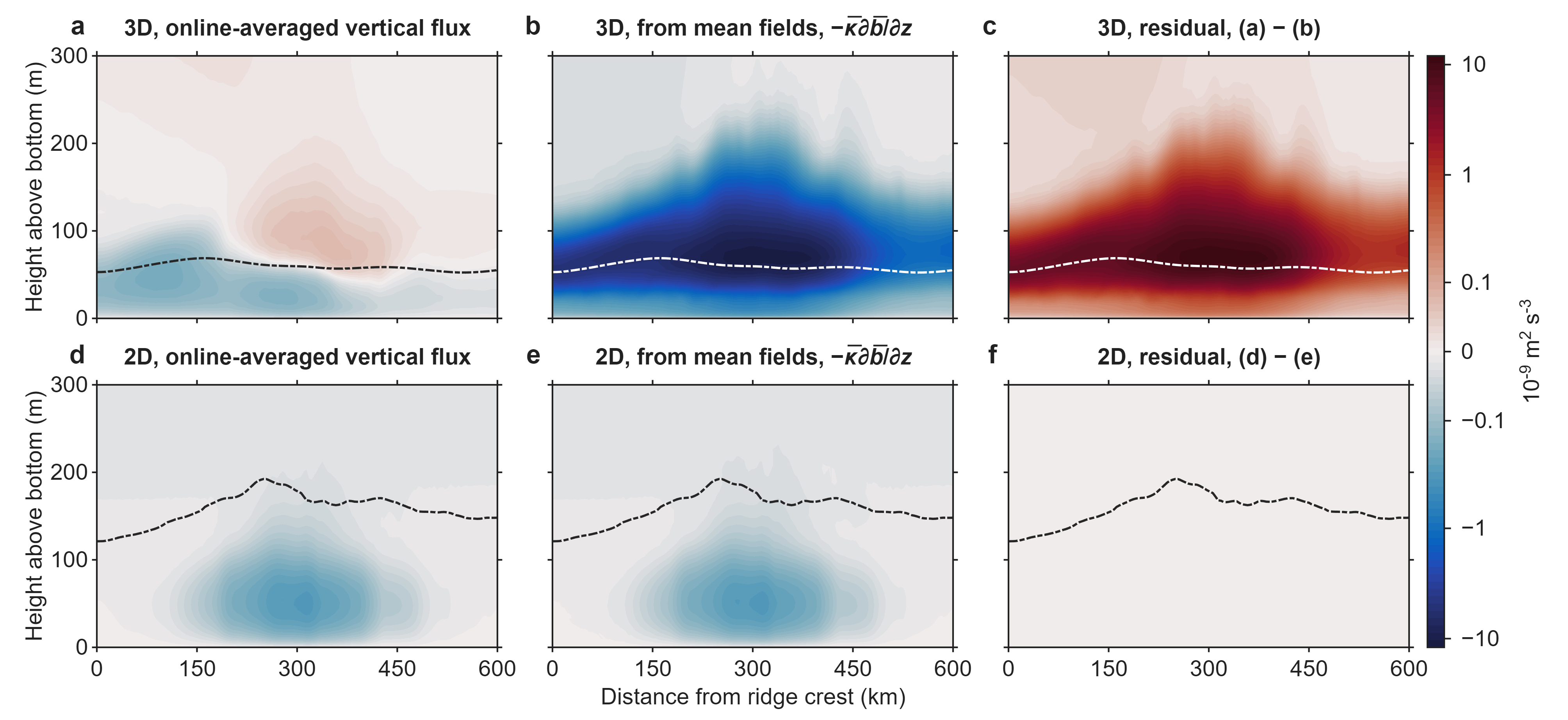}
\caption{Effect of the covariance between  diffusivity and stratification on the vertical buoyancy flux in the 3D simulation (a--c) and the 2D simulation (d--f). (a, d) Vertical component of the online-averaged turbulent buoyancy flux, $\mathcal{B}$, from the vertical mixing scheme and numerical mixing. Without numerical mixing, it would equal $-\overline{\kappa\,\partial b/\partial z}$, where $\kappa$ is the vertical diffusivity. (b, e) Flux implied by the time-mean diffusivity and stratification, $-\overline{\kappa}\,\partial\overline{b}/\partial z$. (c, f) Residuals, (a) minus (b) and (d) minus (e), which include the covariance term, $-\overline{\kappa^\prime\partial b^\prime/\partial z}$, and numerical mixing. 
The diffusivity of the 2D simulation is constant in time, so  the covariance term vanishes  by construction.
All panels share one color scale that is linear within about $\pm5\times10^{-11}$~m$^2$~s$^{-3}$ and logarithmic beyond. 
}
\label{fig:correlation}
\end{figure}

\begin{figure}
\noindent\includegraphics[width=\textwidth]{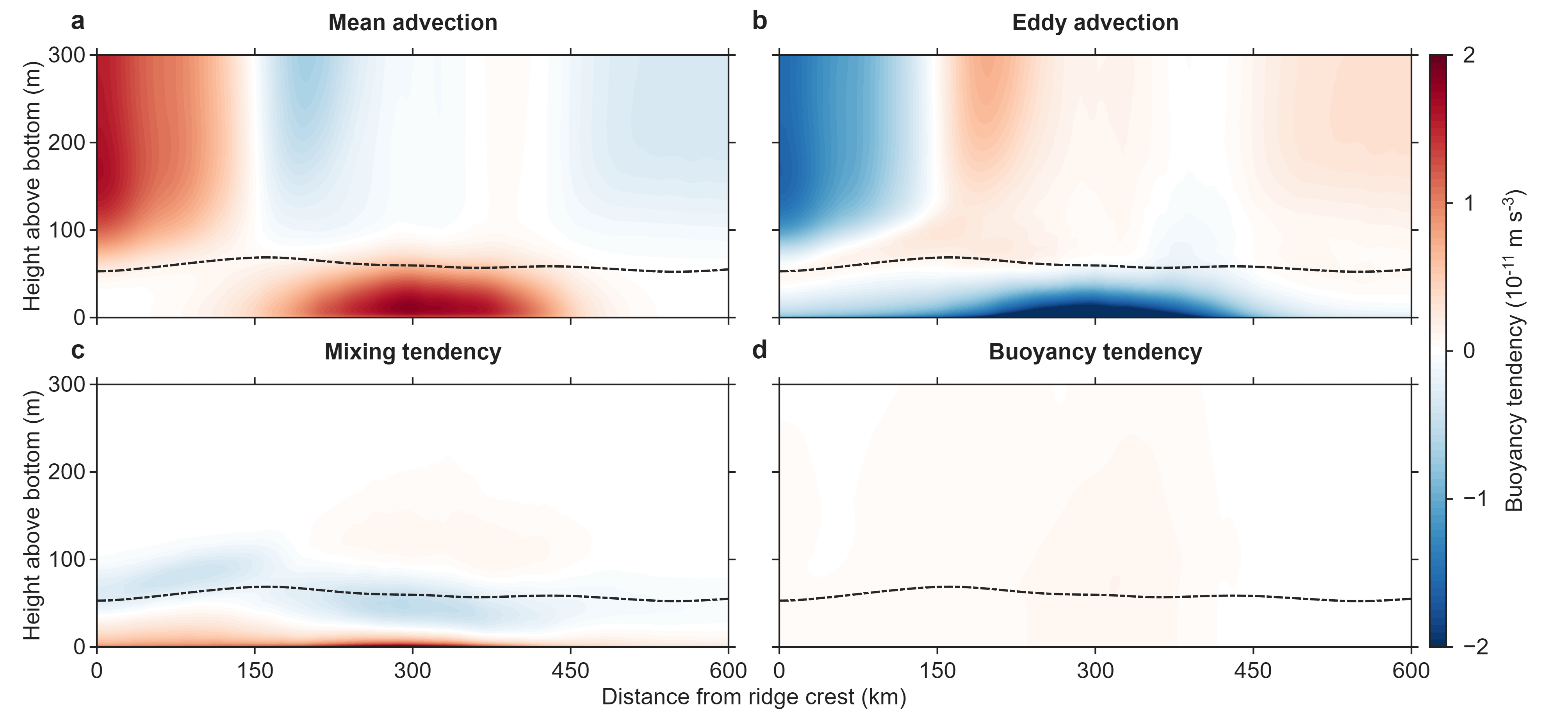}
\caption{Terms of the time-mean buoyancy budget in the 3D simulation. (a) Mean advection, $-\overline{\textbf{u}}\cdot\nabla\overline{b}$. (b) Eddy advection, $-\nabla\cdot\overline{\textbf{u}^\prime b^\prime}$. (c) Mixing tendency, $\tilde{\omega}|\nabla\overline{b}|$. (d) Buoyancy tendency, $\partial\overline{b}/\partial t$, diagnosed as the sum of (a)--(c). The terms are averaged over model years 16--20, along the ridge, and over the two flanks, with red for buoyancy gain and blue for buoyancy loss. 
Dash-dot lines mark the time-mean top of the BBL diagnosed by KPP. The interior upwelling around the mid-slope between 100 and 200~m HAB in (c) is comparable in magnitude to the buoyancy tendency in (d), indicating that the residual advection does not balance it. This differs from the Pacific profile in Figure 3d, where the three terms sum to about $0.01\times10^{-11}$~m~s$^{-3}$; the ridge simulation is still warming slowly over these years. The eddy advection exceeds the color scale near the seafloor around the mid-slope, reaching $-3.2\times10^{-11}$~m~s$^{-3}$.}
\label{fig:budgetterms}
\end{figure}

\begin{figure}
\noindent\includegraphics[width=\textwidth]{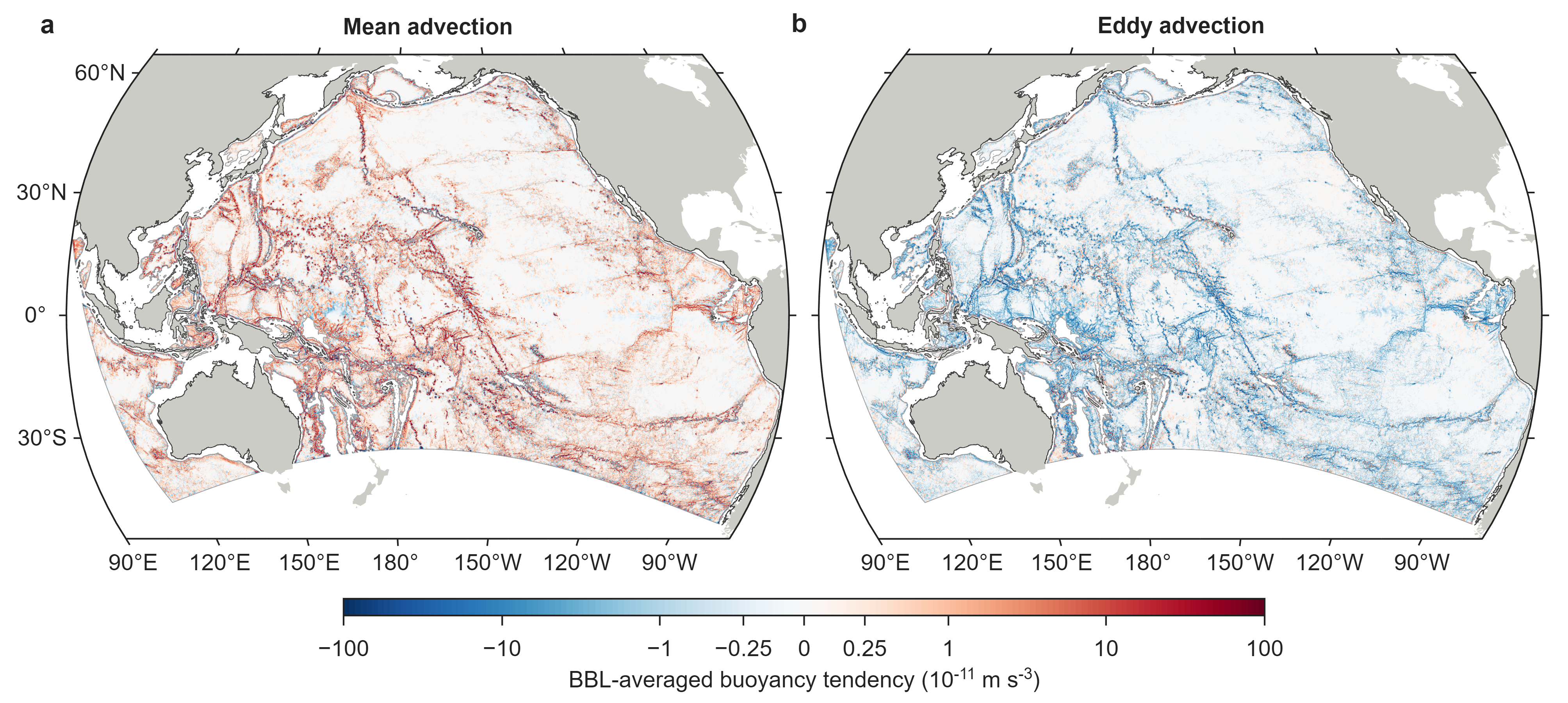}
\caption{Near-bottom mean and eddy advection of buoyancy in the Pacific simulation. (a) Mean advection, $-\overline{\textbf{u}}\cdot\nabla\overline{b}$, and (b) eddy advection, $-\nabla\cdot\overline{\textbf{u}^\prime b^\prime}$, averaged over 2019--2021 and from the seafloor to the local time-mean BBL thickness from KPP, $h_\mathrm{BBL}$. Red marks buoyancy gain and blue buoyancy loss, on a color scale that is linear within about $\pm2.5\times10^{-12}$~m~s$^{-3}$ and logarithmic beyond. 
}
\label{fig:advectionmaps}
\end{figure}

\begin{figure}
\noindent\includegraphics[width=\textwidth]{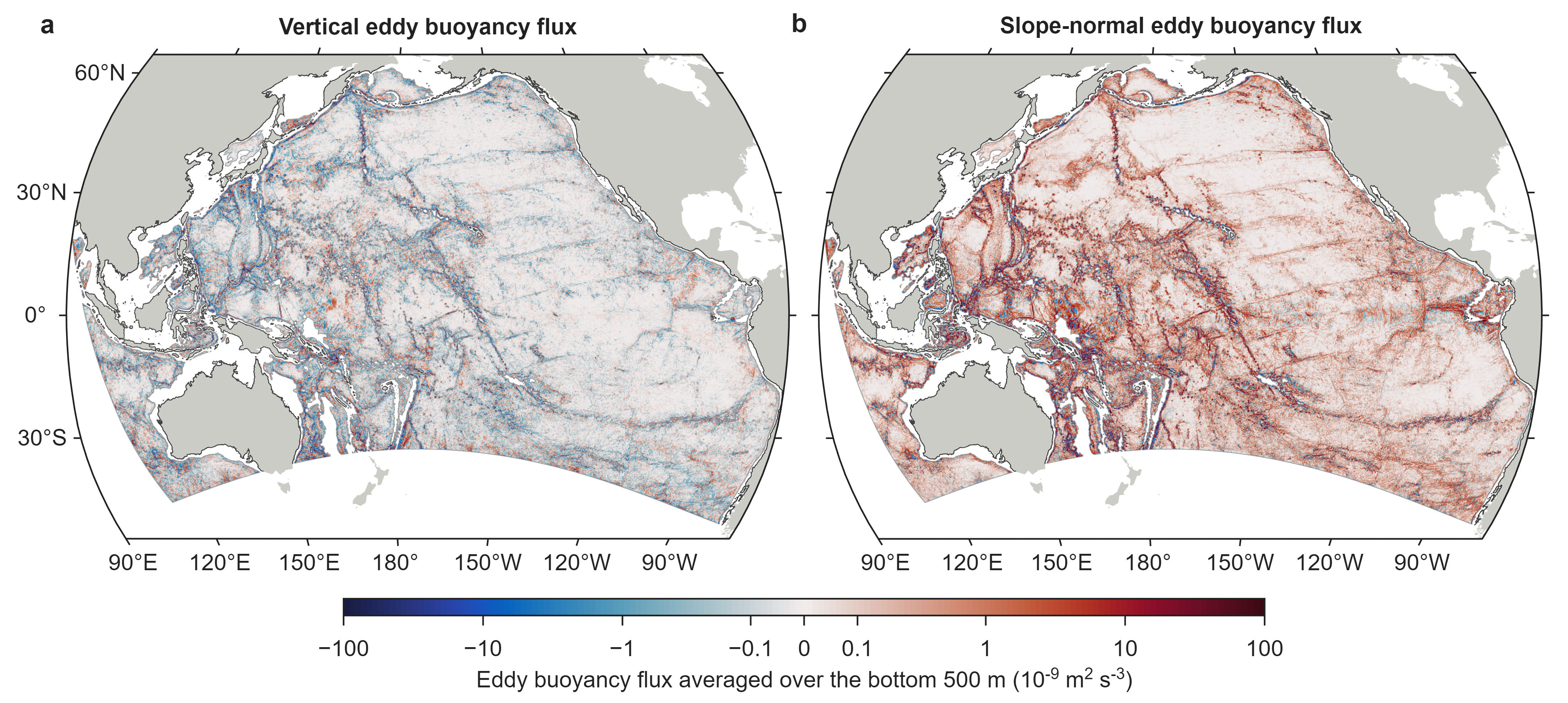}
\caption{Near-bottom eddy buoyancy fluxes in the Pacific simulation. (a) Vertical eddy buoyancy flux, $\overline{w^\prime b^\prime}$, and (b) slope-normal eddy buoyancy flux, $\overline{{w_\perp}^\prime b^\prime}$, averaged over 2019--2021 and over the bottom 500~m (from the seafloor to 500~m above it, as in Figure 4e), on the seafloor deeper than 2,000~m. Red marks upward flux (away from the seafloor in b) and blue downward flux, on a color scale that is linear within about $\pm1\times10^{-10}$~m$^2$~s$^{-3}$ and logarithmic beyond.
}
\label{fig:fluxmaps}
\end{figure}

\begin{figure}
\centering
\includegraphics[width=0.6824\textwidth]{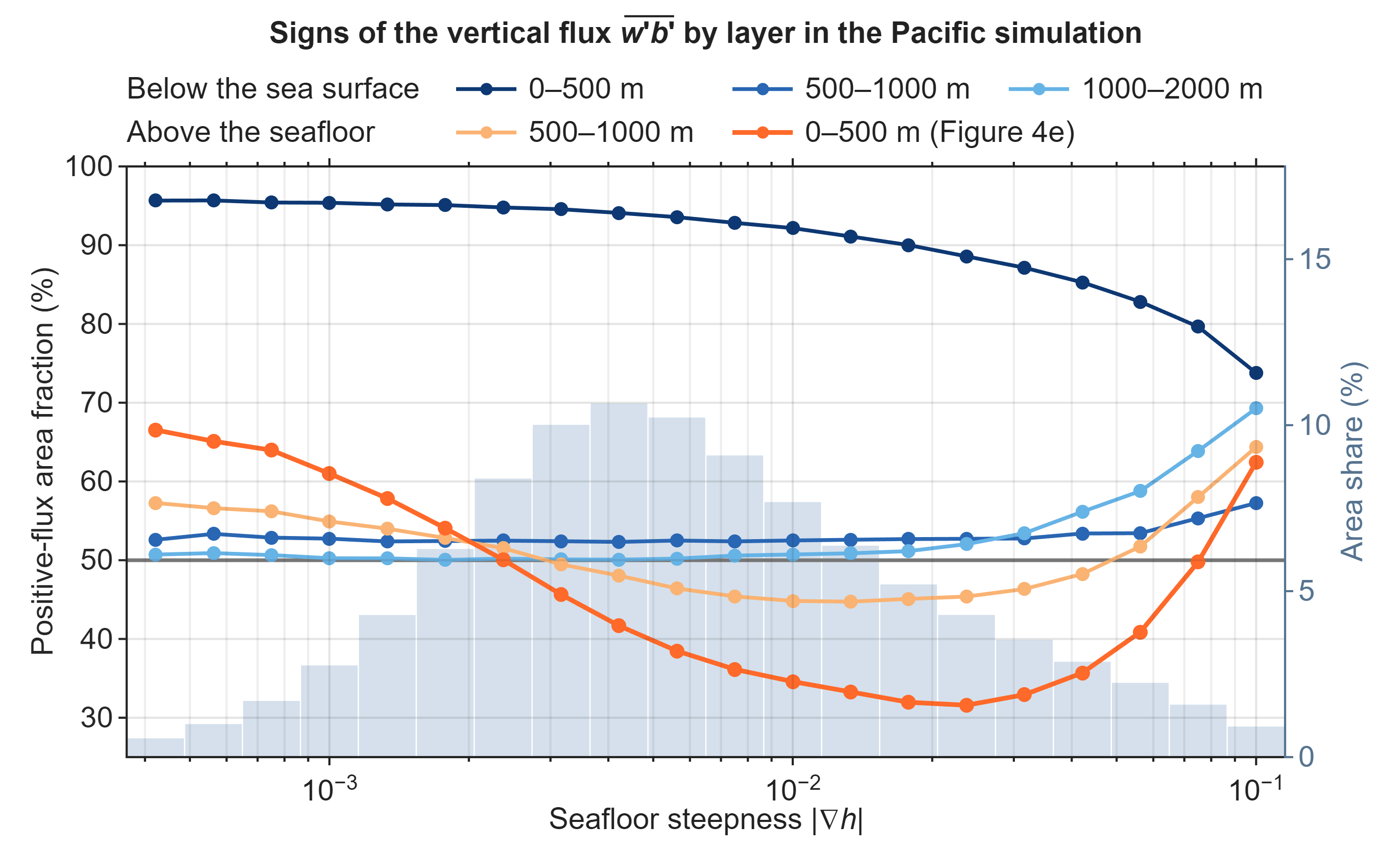}
\caption{Sign of the vertical eddy buoyancy flux over different depth ranges in the Pacific simulation. Fraction of the seafloor area where the time-mean (2019--2021) vertical eddy buoyancy flux, $\overline{w^\prime b^\prime}$, integrated over a layer, is upward, as a function of seafloor steepness, $|\nabla h|$. The layers lie 0--500, 500--1,000, and 1,000--2,000~m below the time-mean sea surface (blue) and 500--1,000 and 0--500~m above the seafloor (orange). The curve for the bottom 500~m is the vertical-flux curve of Figure 4e. As in Figure 4e, only seafloor deeper than 2,000~m is analyzed, the horizontal line marks 50\%, and the bars show the area share of each steepness bin.}
\label{fig:layerflux}
\end{figure}

\begin{figure}
\noindent\includegraphics[width=\textwidth]{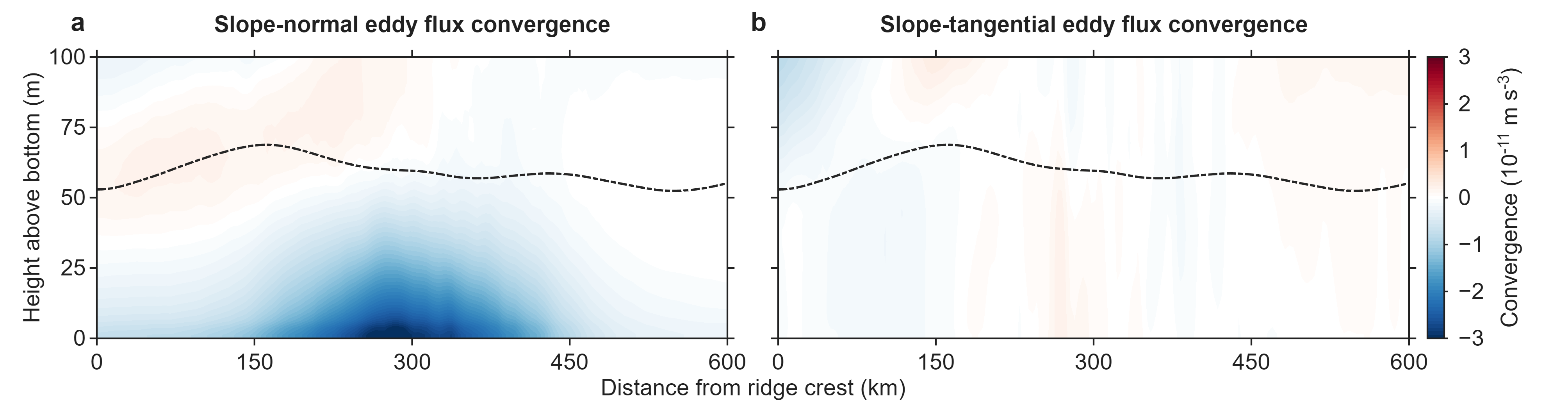}
\caption{Convergence of the slope-normal and slope-tangential eddy buoyancy fluxes over the bottom 100~m in the 3D simulation. (a) $-\partial\overline{{w_\perp}^\prime b^\prime}/\partial n$ and (b) $-\partial\overline{{u_\mathrm{t}}^\prime b^\prime}/\partial s$, where $n$ and $s$ are the slope-normal and downhill slope-tangential coordinates, and $u_\mathrm{t} = u_\mathrm{d}\cos\alpha - w\sin\alpha$ is the downhill slope-tangential velocity. We differentiate (a) along model columns and (b) along terrain-following levels, so that their sum reproduces the eddy advection in Figure~\ref{fig:budgetterms}b. Dash-dot lines mark the time-mean top of the BBL diagnosed by KPP.}
\label{fig:convergence}
\end{figure}

\noindent\textbf{Contents of this file}
\begin{enumerate}
\item Text S1
\item Figures~\ref{fig:diffusivity2D} to \ref{fig:convergence}
\end{enumerate}

\noindent\textbf{Introduction}

This supporting information contains one text and ten figures. Text S1 describes how the residual streamfunction in Figure 2e is computed in temperature classes (i.e.,~in buoyancy coordinates) and remapped to height above bottom (HAB). Figures~\ref{fig:diffusivity2D}, \ref{fig:bbldefinitions}--\ref{fig:budgetterms}, and \ref{fig:convergence} show the idealized ridge simulations, averaged along the ridge and over its two flanks as in Figure 2 of the main text. Figure~\ref{fig:spinup} shows the spin-up of the 3D ridge simulation. Figures~\ref{fig:advectionmaps}--\ref{fig:layerflux} show the Pacific simulation over 2019--2021 on the seafloor deeper than 2,000~m, as in Figures 3 and 4 of the main text. In plots showing ridge sections, dash-dot lines mark the top of the bottom boundary layer (BBL): the time-mean BBL thickness diagnosed by the K-Profile Parameterization (KPP) in the 3D simulation and, because KPP is off in the 2D simulation, the height at which the time-mean temperature first exceeds its near-bottom value by 0.001$^\circ$C, a threshold that broadly reproduces the KPP BBL thickness when applied to the 3D simulation (Figure~\ref{fig:bbldefinitions}).

\noindent\textbf{Text S1. Temperature classes and the residual streamfunction}

We compute the residual streamfunction of the 3D simulation, $\Psi_\mathrm{res}$ (Equation 3 of the main text), from 1,830 daily snapshots of temperature and velocity over model years 16--20. In each snapshot, we remap the water column at every cross-ridge velocity point into fixed temperature classes, which are also isopycnal classes because the equation of state is linear in temperature.  At each velocity point, we average the temperatures at the two adjacent tracer points. We interpolate temperature linearly between level centers and hold it constant between the outermost centers and the boundaries. We treat velocity as uniform within each level. The thickness and transport of each level are divided analytically among the classes according to the reconstructed temperature. This conserves the total thickness and transport of every column.
We then average the thickness and transport of each class in time, along the ridge, and over the two flanks. Taking downhill transport as positive on both flanks, we sum the transport from the coldest to the warmest class. This  gives $\Psi_\mathrm{res}$ at each temperature class edge, $\theta^*$.

To show $\Psi_\mathrm{res}$ against HAB (Figure 2e), we place each class edge at the time-mean HAB of its isopycnal, defined as the time-mean thickness of the water colder than $\theta^*$,
\begin{equation}
\tilde{z}_*(x,\theta^*) = \overline{\int_{0}^{h} \mathcal{H}\left[\theta^* - \theta(x,y,\tilde{z}^\dagger,t)\right]\mathrm{d}\tilde{z}^\dagger}.
\label{eq:isopycnalHAB}
\end{equation}
An alternative would place each edge at the HAB where the time-mean temperature equals $\theta^*$. This fails near the seafloor, where the time-mean temperature is lowest but individual snapshots contain colder water. All class edges colder than the time-mean near-bottom temperature would then lie at the seafloor, and the transport between them would collapse onto it.

The temperature classes are 0.001$^\circ$C wide below 1.3$^\circ$C, and 0.1$^\circ$C wide above it. Within 600 km of the ridge crest, the 1.3$^\circ$C edge lies at least 1,100 m above the seafloor.
Near the seafloor, $\tilde{z}_*$ increases rapidly with $\theta^*$, so the classes must be narrow there to keep neighboring edges close in height. In the bottom 100~m, the 0.001$^\circ$C classes are typically about 3~m thick, comparable to the model's level spacing. Halving the width of the 0.001$^\circ$C classes leaves $\Psi_\mathrm{res}$ (Figure 2e) nearly unchanged, with a root-mean-square change of 0.3\%. Using 0.1$^\circ$C classes throughout instead reduces the peak uphill transport of $\Psi_\mathrm{res}$ from 0.22 to 0.06~m$^2$~s$^{-1}$.

\end{article}
\clearpage

